\documentclass[12pt]{article}

\usepackage{amsmath,amssymb,amsthm}
\usepackage{bm}
\usepackage{graphicx}
\usepackage{booktabs}
\usepackage[margin=3cm, top=2.6cm,bottom=2.6cm]{geometry}
\usepackage[T1]{fontenc}
\usepackage[utf8]{inputenc}
\usepackage{lmodern}
\usepackage[natbibapa]{apacite}
\usepackage[colorlinks=true,linkcolor=blue,citecolor=blue,urlcolor=blue]{hyperref}

\newtheorem{definition}{Definition}
\newtheorem{proposition}{Proposition}
\newtheorem{remark}{Remark}
\newtheorem{corollary}{Corollary}

\newcommand{\BD}{\mathrm{BD}}
\providecommand{\sBD}{\overline{\mathrm{BD}}}

\begin{document}

\title{Bregman Divergence for Spatial Association: A Unified Framework and New Measures  of Spatial Association}

\author{Ronny O. Vallejos\thanks{Corresponding author. E-mail: ronny.vallejos@usm.cl}\\
  Departamento de Matemática\\ Universidad Técnica Federico Santa María, Chile\\[6pt]
  Jonathan Acosta\\
  Departamento de Estadística\\ Pontificia Universidad Católica de Chile\\[6pt]
  Dipak K. Dey\\
  Department of Statistics\\
  University of Connecticut, USA}
\date{}
\maketitle
\begin{abstract}
Moran's and Geary's coefficients, the variogram and cross-variogram, the
codispersion coefficient and the mark variogram are basic tools of exploratory
spatial data analysis. Almost all of them compare observations through squared
differences, which makes them sensitive to a few extreme values and limits them
to absolute comparisons. We show that all of them can be written through Bregman
divergences, either as minimizers or as ratios of sums of divergences. Replacing
the quadratic generator yields new statistics, including Bregman versions of
Geary's coefficient, the variogram and the cross-variogram, with simple reference
values under permutation; the generator $-\log t$ compares observations in
relative terms and makes the variogram and cross-variogram unit-free. For
heavy-metal concentrations in moss from the Kola Peninsula, the classical
summaries, dominated by a few sites near nickel--copper smelters, show little
spatial structure in nickel beyond a few tens of kilometres and do not detect its
association with mineral dust, whereas the scale-invariant generator reveals a
regional trend and a moderate association. The generating function is thus a
modeling choice that can change the conclusions of an exploratory spatial
analysis.
\end{abstract}


\section{Introduction}\label{sec-intro}

Exploratory analysis of spatial data relies on a small number of summaries of
spatial association. For areal data, the Moran \citep{moran1950} and Geary
\citep{geary1954} coefficients compare the values observed at neighboring
units; for geostatistical data, the empirical variogram describes how
dissimilarity between observations grows with distance \citep{cressie1993},
and the cross-variogram \citep{Wackernagel2003} and the codispersion
coefficient \citep{RukhinVallejos2008} extend this description to the
association between two variables; and for marked point patterns, the mark
variogram and related functions measure whether the marks of nearby points
are more or less similar than those of arbitrary pairs of points
\citep{IllianEtAl2008}. These summaries are usually introduced separately,
each with its own motivation, and almost all of them compare observations
through squared differences. Some connections are known: the Moran
coefficient is the slope of the Moran scatterplot \citep{Anselin1996}, and
Moran's and Geary's coefficients have classical expressions in terms of
pairwise squared differences \citep{CliffOrd1981}. The general cross-product statistic $\Gamma=\sum_{i,j}w_{ij}Y_{ij}$
\citep{HubertEtAl1981,Getis1991} shows that several of these summaries share
a common form, but it places no structure on the pairwise scores $Y_{ij}$; it
does not indicate which scores other than squared differences or cross-products
are appropriate, which properties they should have, or how summaries such as
the codispersion coefficient, which are not $\Gamma$ statistics, fit the same
pattern. 

Such a generalization matters in practice because environmental
variables are often positive, strongly skewed and measured in different
units, and summaries based on squared differences are then dominated by a
few extreme observations and describe absolute rather than relative
differences. Ratios such as Moran's, Geary's and the codispersion coefficients
do not depend on the measurement units, but the variogram, the cross-variogram
and the mark variogram do. For the variogram, robust estimators \citep{CressieHawkins1980,Genton1998} and
variograms of lower order, such as the madogram \citep{Emery2005}, reduce the
influence of extreme values, but they still compare observations only through
their differences. Relative variograms, used in mining geostatistics for skewed
variables, scale these differences by the local level of the data
\citep{IsaaksSrivastava1989}, but they are modifications of the variogram alone
and do not indicate how the other summaries above should be modified in the
same way.

A divergence quantifies the dissimilarity between vectors, functions or
probability distributions; unlike a metric, it need not be symmetric or
satisfy the triangle inequality. Bregman divergences \citep{Bregman:1967}
form a broad class that includes the squared Euclidean and Mahalanobis
distances, the Kullback--Leibler divergence and the Itakura--Saito distance,
and have found many uses in statistics and machine learning
\citep{Banerjee:2005,Kulis:2009}. Several Bregman representations of
nonspatial summaries are known in isolation. \citet{Banerjee:2005} showed
that the arithmetic mean minimizes the expected Bregman divergence in its
second argument for every generating function, and \citet{NielsenNock2009}
showed that the left-sided centroid is a quasi-arithmetic mean in the sense
of \citet{Kolmogorov:1930} and \citet{Nagumo1930}. Trimmed Bregman centroids
were studied by \citet{Brecheteau2021}, and the LogDet divergence coincides
with Stein's loss \citep{JamesStein1961}. These results are scattered across the machine learning and robust statistics literatures, and their common structure has not been recognized. More importantly, Bregman divergences have not, to our knowledge, been used to define or generalize measures of spatial association.

This paper shows that classical summaries of location and of spatial
association are governed by three choices: the generating function, the
argument of the divergence that is minimized, and the set over which the
minimization is carried out. With the quadratic generator, the usual spatial
summaries reduce to four constructions. Moran's coefficient is the
coefficient of a Bregman projection and also a difference of two
divergences; Geary's coefficient, the empirical variogram and the mark
variogram are the same ratio of sums of divergences under three weighting
schemes, namely a fixed weights matrix, the indicator of a lag class and
kernel weights; the cross-variogram is a difference of two divergences; and
the codispersion coefficient is the signed geometric mean of the
coefficients of two Bregman projections between vectors of increments.

This representation is not only a reinterpretation of known statistics.
Replacing the quadratic generator by a general one gives new measures of
spatial association, and we state here what is new in each case. The Bregman
Geary coefficient is a normalized $\Gamma$ statistic, but with pairwise scores
derived from a convex generator, which determines their invariance properties.
The Bregman variogram with $\psi(t)=-\log t$ is closely related to the pairwise
relative variogram \citep{IsaaksSrivastava1989}; what is new is that the same
generator also yields matching versions of Geary's coefficient, the
cross-variogram, the codispersion coefficient and the mark variogram. The
weighted Moran coefficients differ from earlier population adjustments
\citep{Oden1995,AssuncaoReis1999} in that the weights enter through the
generator and determine both the centering and the projection. Finally, we
propose a Kullback--Leibler measure of segregation between mark types as a
function of distance, related to the spatial entropy decomposition of
\citet{Altieri2018}. To our knowledge, none of these statistics has been
proposed in this form. The Bregman versions of Geary's coefficient, the
variogram, the cross-variogram and the mark variogram have simple expected
values under random permutation of the data, and Monte Carlo envelopes can be
obtained for all the statistics. The generators $\psi(t)=t^2$,
$t\log t$ and $-\log t$ form a family that moves from absolute to purely
relative comparisons. With the last one, the variogram, the cross-variogram and
the mark variogram are themselves free of the measurement units, without any
normalization; the price is that invariance under translations is lost and that
values close to zero become influential. The usual analysis of log-transformed data is
recovered, to second order, as this scale-invariant end of the family.

An application to heavy-metal concentrations in moss from the Kola
Peninsula shows that these choices change scientific conclusions. The
classical variogram and codispersion coefficient, dominated by a few sites
near nickel--copper smelters, show little spatial structure in nickel beyond a
few tens of kilometres and do not detect its association with mineral dust, whereas
the scale-invariant generator reveals a regional trend and a moderate
association.

Section~\ref{sec:Bregman} introduces Bregman divergences,
Section~\ref{sec:summaries} summarizes the results on location and
dispersion that are used later, Section~\ref{sec:spatial} addresses areal,
geostatistical and marked point pattern data, Section~\ref{sec:application}
presents the application, and Section~\ref{sec:conclusion} concludes.
Proofs are given in Web Appendix~A of the Supplementary Material. Further
results on univariate and multivariate summaries, namely Bregman
characterizations of the sample mode and of the sample covariance matrix,
left centroids and trimmed versions, are given in Web Appendix~B, and an
illustration of these results with air-quality data from Santiago, Chile,
is given in Web Appendix~C. Web Appendix~D shows that $-\log t$ is, up to a
positive factor and an affine term, the only scale-invariant generator.

\section{Preliminaries and Background}

\subsection{Bregman Divergence}\label{sec:Bregman}
\begin{definition}\label{BD}
Let $\Omega\subset \mathbb{R}^n$ be a nonempty convex set, and let $\Psi: \Omega \longrightarrow \mathbb{R}$ a strictly convex and differentiable function. The Bregman divergence with respect to $\Psi$ for $\bm x, \bm y \in \Omega$ is defined through
\begin{equation}
    \mathrm{BD}_{\Psi}(\bm x,\bm y)=\Psi(\bm x)- \Psi(\bm y)-(\bm x-\bm y)^{\top}\nabla \Psi(\bm y),
\end{equation}
where $\nabla \Psi$ is the gradient of $\Psi$.
\end{definition}
From Definition \ref{BD}, it is straightforward to see that the Bregman divergence represents the difference between the convex function $\Psi(\bm{x})$ and its first-order Taylor expansion at $\bm{y}$. A geometric interpretation in the plane, provided by \cite{Zhang:2009}, describes $\mathrm{BD}_{\Psi}(\bm{x}, \bm{y})$ as the vertical distance between the graph of $\Psi$ and a tangent line to $\Psi$.

An important particular case arises when the generating function is separable. Specifically, let $\Omega=\mathcal{I}^n$, where $\mathcal{I}\subseteq\mathbb R$ is an open interval, and consider $\Psi(\bm x)=\sum_{i=1}^n\psi(x_i)$, where $\psi:\mathcal{I}\to\mathbb R$ is strictly convex and differentiable. In this case, the Bregman divergence can be expressed as
\begin{equation}\label{eq:separable_BD}
\mathrm{BD}_{\Psi}(\bm x,\bm y)
=\sum_{i=1}^n D_\psi(x_i,y_i),
\end{equation}
where $D_\psi(x_i,y_i)=\psi(x_i)-\psi(y_i)
-\psi'(y_i)(x_i-y_i)$.
For example, choosing $\psi(t)=t^2$ yields $\Psi(\bm x)=\bm x^\top\bm x$, and the corresponding Bregman divergence is the squared Euclidean distance,
$\mathrm{BD}_{\Psi}(\bm x,\bm y)=\|\bm x-\bm y\|_2^2$.

For a strictly convex $\Psi$, $\mathrm{BD}_{\Psi}(\bm x,\bm y)\ge0$, with equality if and only if $\bm x=\bm y$; the divergence is convex in $\bm x$ but in general neither symmetric nor convex in $\bm y$, so it is not a metric. Further properties, and a table of divergences generated by common convex functions, are given by \cite{Banerjee:2005}; uses of Bregman divergences in Bayesian model diagnostics and assessment are discussed by \cite{Goh:2014,Goh:2021}.

\subsection{Location and Dispersion Summaries}\label{sec:summaries}
This section collects the results on location and dispersion summaries that are used in Section~\ref{sec:spatial}. Further results are given in Web Appendix~B.

Let $\bm x=(x_1,\ldots,x_n)^{\top}$ be a vector in $\mathbb{R}^n$ containing a random sample of size $n$ from a population with probability density function $f.$ Let $M:\mathbb{R}^n\to\mathbb{R}$ be a mean in the sense of \cite{Kolmogorov:1930}, that is, a continuous, increasing, symmetric function with $M(x\bm 1_n)=x$, where $\bm 1_n$ is the $n$-dimensional vector of ones, that is unchanged when part of the sample is replaced by its own mean; the arithmetic, geometric and harmonic means all satisfy these axioms \citep{Miguel:2016}.

\begin{proposition}\label{Res:mean}
    Let $M$ be a mean associated with $\bm x$. Then
    \begin{equation}
       \overline{x}=\underset{M}{\text{argmin}}\mathrm{BD}_{\Psi}(\bm x, M \bm 1_n),
    \end{equation}
    where $\overline{x}$ is the sample mean,  and $\Psi(\bm x)=\bm x^{\top} \bm x.$
\end{proposition}

\begin{proposition}\label{prop:transformation}
Let $\bm{x}\in \mathcal{I}^n$ and let $g:\mathcal{I}\to\mathbb{R}$ be a continuous and strictly monotone function. Define the transformed vector $\bm{r}=(g(x_1),\ldots,g(x_n))^\top,$ and consider the convex function $\Psi(\bm{r})=\bm{r}^\top\bm{r}$. Then $\mathrm{BD}_{\Psi}(\bm{r},m\bm{1}_n)$ is minimized at $m=\overline r$. Consequently, the corresponding mean on the original scale is
\begin{equation}
M=g^{-1}(m)
=g^{-1}\left(\frac{1}{n}\sum_{i=1}^n g(x_i)\right).
\end{equation}
\end{proposition}

On $\mathcal{I}=\mathbb{R}_+$, $g(x)=\log x$ gives the geometric mean $(\prod_{i=1}^n x_i)^{1/n}$ and $g(x)=1/x$ the harmonic mean $(n^{-1}\sum_{i=1}^n x_i^{-1})^{-1}$. The generating function $\Psi$ is unchanged; the different means arise solely from the transformation $g$.

More generally, if $\Psi$ is twice differentiable with Hessian $\bm H_\Psi(m\bm 1_n)=c(m)\bm W$, where $c(m)>0$ and $\bm W$ is positive definite and free of $m$, then
\begin{equation}\label{eq:xW}
\bar x_{\bm W}=\frac{\bm 1_n^\top\bm W\bm x}{\bm 1_n^\top\bm W\bm 1_n}
=\underset{m}{\operatorname{argmin}}\,\mathrm{BD}_{\Psi}(\bm x,m\bm 1_n),
\end{equation}
which gives the weighted mean for $\Psi(\bm x)=\sum_i w_ix_i^2$ (Lemma~S1 in Web Appendix~B).

The sample mode can also be characterized through Bregman divergences, by changing the representation of the data and the set over which the minimization is performed: whereas the mean is the constant vector nearest to $\bm{x}$, the mode is the degenerate distribution closest to the empirical one (Proposition~S1 in Web Appendix~B).

In the multivariate case, let $\bm x_1,\ldots,\bm x_n\in\mathbb R^p$ be a random sample with mean $\overline{\bm x}$ and covariance matrix $\bm S=n^{-1}\sum_{i=1}^n(\bm x_i-\overline{\bm x})(\bm x_i-\overline{\bm x})^\top$.

The next two results are due to \citet[Proposition~1]{Banerjee:2005}, who
proved them for the expected divergence of a random vector; we state them for a
sample, without and with weights, because they are used in
Section~\ref{sec:spatial}.

\begin{proposition}\label{prop:mult_mean}
Let $\bm x_1,\ldots,\bm x_n\in\mathbb R^p$, and let $\Psi:\mathbb R^p\to\mathbb R$ be a strictly convex and differentiable function. Then, the arithmetic mean is the unique minimizer of the sum of Bregman divergences from the sample observations, that is,
\begin{equation}
\overline{\bm x}=\underset{\bm y\in\mathbb R^p}{\operatorname{argmin}}\sum_{i=1}^n\mathrm{BD}_{\Psi}(\bm x_i,\bm y).
\end{equation}
\end{proposition}

We now consider a trimmed Bregman estimator of location. For a trimming level $\alpha\in [0,1)$, let $h = \lceil (1-\alpha)n \rceil$, with $h\geq1$. The estimator is defined as
\begin{equation*}
\widehat{\bm y}\in\underset{\bm y\in\mathbb R^p}{\operatorname{argmin}}\sum_{i\in S(\bm y)}\mathrm{BD}_{\Psi}(\bm x_i,\bm y),
\end{equation*}
where $S(\bm y)$ contains the indices of the $h$ smallest values of $\mathrm{BD}_{\Psi}(\bm x_i,\bm y)$. The estimator exists and satisfies $\widehat{\bm y}=h^{-1}\sum_{i\in S(\widehat{\bm y})}\bm x_i$ (Lemma~S2 in Web Appendix~B): the generating function determines which observations are retained, but the location estimate for a fixed subset is always its arithmetic mean.

The weighted version of Proposition~\ref{prop:mult_mean} is the following.

\begin{proposition}\label{prop:stat_condition}
Let $\bm x_1,\ldots,\bm x_n\in\mathbb R^p$, and let $\Psi:\mathbb R^p\to\mathbb R$ be a strictly convex and differentiable function. For non-negative weights $w_i\geq0$, with $\sum_{i=1}^n w_i>0$, consider the weighted Bregman divergence minimization
\begin{equation}
\widehat{\bm y}=\underset{\bm y\in\mathbb R^p}{\operatorname{argmin}}\sum_{i=1}^n w_i\mathrm{BD}_{\Psi}(\bm x_i,\bm y).
\end{equation}
Then, the unique minimizer is the weighted arithmetic mean,
\begin{equation}
\widehat{\bm y}=\frac{\sum_{i=1}^n w_i\bm x_i}{\sum_{i=1}^n w_i}.
\end{equation}
\end{proposition}

The trimmed and weighted Bregman estimators illustrate how robust location estimators arise within the Bregman framework. Robustness requires weights that depend on the data, decreasing with the divergence $\mathrm{BD}_{\Psi}(\boldsymbol{x}_i,\boldsymbol{y})$, as in the smoothed mode $M_h$ of Web Appendix~B, or taking values 0--1, as in the trimmed estimator; with fixed weights the estimator is not robust. The generating function then determines which observations are down-weighted, so that Bregman divergences serve both to measure discrepancy and to construct robust estimators.

Since $\mathrm{BD}_\Psi$ is not symmetric, a location measure can also be defined by minimizing in the first argument. The resulting left centroid is the arithmetic mean on the scale $\nabla\Psi$, a quasi-arithmetic mean that depends on $\Psi$, whereas minimizing in the second argument gives $\overline{\bm x}$ for every $\Psi$. Dispersion fits the same framework: for $\Psi(\bm\Sigma)=-\log\det(\bm\Sigma)$, the sample covariance matrix $\bm S$ is the unique minimizer of a criterion whose excess over its minimum is the LogDet divergence $\mathrm{BD}_{\Psi}(\bm S,\bm\Sigma)$ (Proposition~S2 in Web Appendix~B). Left centroids, their trimmed versions and a trimmed LogDet estimator are described in Web Appendix~B and illustrated in Web Appendix~C.

\subsection{Spatial Statistical Framework}\label{sec:pp}
Spatial data are usually classified as areal (lattice) data, geostatistical data and point patterns \citep{cressie1993}. In areal data models and geostatistical models  the locations are fixed and
only the observed values are random. In a point pattern the locations are
themselves random, and a variable measured at each point is called a mark. 
Here we do not describe these types of data in full; for each of them, we only
recall how the association between observations at different locations is
quantified.

In the context of areal data, let $\boldsymbol{x}=(x_1,\dots,x_n)^\top$ be the values of a variable
observed at $n$ spatial units, $\bar x$ its sample mean and
$\boldsymbol{z}=\boldsymbol{x}-\bar x\boldsymbol{1}_n$ the vector of
deviations. We assume that $\boldsymbol{z}\neq\boldsymbol{0}$. In this case, the association between units is described through their
proximity in space, which is encoded in a spatial weights matrix 
$\boldsymbol{W}$, such as a contiguity matrix. Let
$\boldsymbol{W}=(w_{ij})$ be a spatial weights matrix with $w_{ij}\ge 0$ and
$w_{ii}=0$, and define
\[
  S_0=\sum_{i=1}^n\sum_{j=1}^n w_{ij}>0,
  \qquad
  \bar w_i=\frac12\Bigl(\sum_{j=1}^n w_{ij}+\sum_{j=1}^n w_{ji}\Bigr),
  \quad i=1,\dots,n .
\]
The Moran  \citep{moran1950} and  Geary 
\citep{geary1954} coefficients are
\[
  I=\frac{n}{S_0}\,
    \frac{\boldsymbol{z}^\top\boldsymbol{W}\boldsymbol{z}}
         {\boldsymbol{z}^\top\boldsymbol{z}},
  \qquad
  c=\frac{n-1}{2S_0}\,
    \frac{\sum_{i,j} w_{ij}(x_i-x_j)^2}{\sum_{i}(x_i-\bar x)^2}.
\]

The Moran and Geary coefficients summarize spatial dependence through a
single, fixed weights matrix $\boldsymbol{W}$. 

For geostatistical data,
dependence is instead described as a function of distance. Let
$\boldsymbol{s}_1,\dots,\boldsymbol{s}_n\in\mathcal{D}\subset\mathbb{R}^2$
be the locations of the observations and $x_1,\dots,x_n$ the corresponding
values. For a lag $h\ge0$ and a tolerance $\delta>0$, define the lag class
\[
  N(h)=\bigl\{(i,j):\ i\neq j,\
  \|\boldsymbol{s}_i-\boldsymbol{s}_j\|\in[h-\delta,h+\delta]\bigr\},
\]
the set of ordered pairs of distinct locations whose Euclidean separation
falls within a tolerance region around $h$, assumed nonempty. The empirical
 estimator of the variogram \citep{cressie1993} is
\begin{equation}\label{eq:variogama_marginal}
  \widehat\gamma(h)=\frac{1}{2|N(h)|}\sum_{(i,j)\in N(h)}(x_i-x_j)^2.  
\end{equation}

We now turn to the bivariate case, in which the aim is to quantify the spatial association between two variables. Suppose now that a second variable is observed at the same locations, with
values $y_1,\dots,y_n$, and write
$\boldsymbol{u}_i=(x_i,y_i)^\top\in\mathbb{R}^2$. The empirical
cross-variogram \citep{Wackernagel2003} and the sample codispersion coefficient
\citep{RukhinVallejos2008} for the lag class $N(h)$ are
\begin{align*}
  \widehat\gamma_{xy}(h)&=\frac{1}{2|N(h)|}\sum_{(i,j)\in N(h)}(x_i-x_j)(y_i-y_j),
   \\
  \widehat\rho_{xy}(h)&=\frac{\widehat\gamma_{xy}(h)}
  {\{\widehat\gamma_x(h)\,\widehat\gamma_y(h)\}^{1/2}},
\end{align*}
where $\widehat\gamma_x(h)$ and $\widehat\gamma_y(h)$ are the
empirical variograms of the two variables as \eqref{eq:variogama_marginal}. We assume that $x_i\neq x_j$ and
$y_k\neq y_l$ for some $(i,j),(k,l)\in N(h)$, so that
$\widehat\gamma_x(h)>0$ and $\widehat\gamma_y(h)>0$. Let
$\widehat{\boldsymbol{\Gamma}}(h)$ be the $2\times2$ matrix with diagonal
entries $\widehat\gamma_x(h)$ and $\widehat\gamma_y(h)$ and off-diagonal
entries $\widehat\gamma_{xy}(h)$, and let $\mathbb{S}^2$ denote the space of
symmetric $2\times2$ matrices.

Spatial association then concerns whether the marks of points at distance $r$
are more or less similar than the marks of arbitrary pairs of points.
Replacing the indicator of the lag class $N(h)$ by kernel weights, and the
squared difference by a general symmetrized divergence, leads to the
definition below.

Let $\boldsymbol{s}_1,\dots,\boldsymbol{s}_n$ be the points of a pattern
observed in a window $\mathcal{R}\subset\mathbb{R}^2$, with real marks
$m_1,\dots,m_n$ taking values in an interval $\mathcal{M}\subset\mathbb{R}$,
and let $\psi:\mathcal{M}\to\mathbb{R}$ be strictly convex and
differentiable. For a distance $r>0$, let
\[
  \omega_{ij}(r)=\kappa_\eta\bigl(\|\boldsymbol{s}_i-\boldsymbol{s}_j\|-r\bigr)
  \,e_{ij}\ge0,\qquad i\neq j,
\]
where $\kappa_\eta$ is a smoothing kernel with bandwidth $\eta>0$ and $e_{ij}$ is
an edge-correction weight, such as the translation correction
$e_{ij}=1/|\mathcal{R}\cap(\mathcal{R}+\boldsymbol{s}_i-\boldsymbol{s}_j)|$
\citep{IllianEtAl2008}, and assume $\sum_{i\neq j}\omega_{ij}(r)>0$. Write
$\boldsymbol{\Omega}(r)=(\omega_{ij}(r))$, with zero diagonal.

\section{Spatial Measures}\label{sec:spatial}
 In this section we show that classical exploratory summaries for each of these three types can be written in terms of Bregman divergences, either as the solution of an optimization problem of the kind studied in Section \ref{sec:summaries}, or as a ratio of sums of divergences, and that this perspective also suggests new statistics.

Throughout this section we use the quadratic generators
\[
  q(t)=\frac{1}{2}\,t^2,\quad t\in\mathbb{R},
  \qquad\text{and}\qquad
  \Psi_{\boldsymbol{A}}(\boldsymbol{u})
  =\frac{1}{2}\,\boldsymbol{u}^\top\boldsymbol{A}\boldsymbol{u},
  \quad \boldsymbol{u}\in\mathbb{R}^n,
\]
where $\boldsymbol{A}$ is a symmetric positive definite matrix unless stated
otherwise. Then $D_q(a,b)=\frac{1}{2}(a-b)^2$ and
$\BD_{\Psi_{\bm{A}}}(\bm{u},\bm{v})
=\frac{1}{2}(\bm{u}-\bm{v})^\top\bm{A}
(\boldsymbol{u}-\boldsymbol{v})$; in particular
$\BD_{\Psi_{\boldsymbol{I}_n}}(\boldsymbol{u},\boldsymbol{v})
=\sum_{i=1}^n D_q(u_i,v_i)$, where $\boldsymbol{I}_n$ denotes the
$n\times n$ identity matrix. Since $\BD_{\lambda\Psi}=\lambda\BD_\Psi$ for
$\lambda>0$, the factor $\frac{1}{2}$ changes neither the minimizers of
Section~\ref{sec:summaries}  nor any of the ratios below; it is chosen so that the variogram estimators take their classical form without additional constants. Because the pairs of observations compared below have no natural order, we
also use the symmetrized divergence
\[
  \sBD_\psi(a,b)=\frac{1}{2}\bigl\{D_\psi(a,b)+D_\psi(b,a)\bigr\}
  =\frac{1}{2}\,(a-b)\bigl\{\psi'(a)-\psi'(b)\bigr\},
\]
defined for a strictly convex and differentiable $\psi$ on an interval of
$\mathbb{R}$. Note that $\sBD_q=D_q$.

The projection results, Propositions~\ref{prop:moran} and~\ref{prop:codisp}, use
only the quadratic generators $\Psi_{\boldsymbol{A}}$ and are weighted least
squares projections. Nonquadratic generators enter mainly through the pairwise
divergences $\sBD_\psi$.

\subsection{Areal Data}\label{sec:areal}

For areal data, the pairs of units to be compared are fixed by the weights
matrix $\boldsymbol{W}$, and we begin by showing that Moran's coefficient is,
up to a constant, the coefficient of the Bregman projection of the spatially
lagged deviations $\boldsymbol{W}\boldsymbol{z}$ onto $\boldsymbol{z}$.

\begin{proposition}\label{prop:moran}
Let $\boldsymbol{A}$ be symmetric positive definite and
$\boldsymbol{z}\neq\boldsymbol{0}$. The problem
$$\min_{\beta\in\mathbb{R}}
\BD_{\Psi_{\boldsymbol{A}}}(\boldsymbol{W}\boldsymbol{z},\beta\boldsymbol{z})$$
has the unique solution
  $\beta_{\boldsymbol{A}}=
  \frac{\boldsymbol{z}^\top\boldsymbol{A}\boldsymbol{W}\boldsymbol{z}}
       {\boldsymbol{z}^\top\boldsymbol{A}\boldsymbol{z}}.$
In particular $\beta_{\boldsymbol{I}_n}=(S_0/n)\,I$, that is,
$I=(n/S_0)\,\beta_{\boldsymbol{I}_n}$.
\end{proposition}

Proposition~\ref{prop:moran} is the spatial counterpart of
Proposition~\ref{Res:mean}: the sample mean is the scalar $M$ for which
$M\boldsymbol{1}_n$ is closest to $\boldsymbol{x}$, whereas the Moran
coefficient is, up to the factor $n/S_0$, the scalar $\beta$ for which
$\beta\boldsymbol{z}$ is closest to the spatially lagged deviations
$\boldsymbol{W}\boldsymbol{z}$. It can also be obtained from the derivative
formula of Lemma~S1, with
$\boldsymbol{y}(\beta)=\beta\boldsymbol{z}$ in place of $m\boldsymbol{1}_n$.
Geometrically, $\beta_{\boldsymbol{I}_n}$ is the slope of the least squares
line through the origin in the Moran scatterplot of
$\boldsymbol{W}\boldsymbol{z}$ against $\boldsymbol{z}$ \citep{Anselin1996};
when $\boldsymbol{W}$ is row-standardized, $S_0=n$ and this slope is exactly
$I$.

For a general $\boldsymbol{A}$, \eqref{eq:xW} shows that the
minimizer of $\BD_{\Psi_{\boldsymbol{A}}}(\boldsymbol{x},M\boldsymbol{1}_n)$
over $M\in\mathbb{R}$ is the $\boldsymbol{A}$-weighted mean
$\bar x_{\boldsymbol{A}}=\boldsymbol{1}_n^\top\boldsymbol{A}\boldsymbol{x}/
\boldsymbol{1}_n^\top\boldsymbol{A}\boldsymbol{1}_n$. Centering with respect
to this location,
$\boldsymbol{z}_{\boldsymbol{A}}=\boldsymbol{x}-\bar x_{\boldsymbol{A}}
\boldsymbol{1}_n$, leads to the family of weighted Moran coefficients
\[
  I_{\boldsymbol{A}}=\frac{n}{S_0}\,
  \frac{\boldsymbol{z}_{\boldsymbol{A}}^\top\boldsymbol{A}\boldsymbol{W}
        \boldsymbol{z}_{\boldsymbol{A}}}
       {\boldsymbol{z}_{\boldsymbol{A}}^\top\boldsymbol{A}
        \boldsymbol{z}_{\boldsymbol{A}}},
\]
indexed by the generating function $\Psi_{\boldsymbol{A}}$, which reduces to
$I$ for $\boldsymbol{A}=\boldsymbol{I}_n$. When
$\boldsymbol{A}=\mathrm{diag}(a_1,\dots,a_n)$, $(S_0/n)\,I_{\boldsymbol{A}}$
is the weighted least squares slope in the Moran scatterplot, unit $i$
receiving weight $a_i$. For areal rates, for instance, $a_i$ may be taken
proportional to the population at risk in unit $i$, so that units whose
values are estimated more precisely have more influence on the measure of
spatial association. Other population adjustments of Moran's coefficient were proposed by
\citet{Oden1995} and \citet{AssuncaoReis1999}.

The next result expresses $I$ through divergences between individual
observations rather than between vectors.

\begin{proposition}\label{prop:moran-decomp}
With $q(t)=\frac{1}{2} t^2$,
 $$I=\frac{n}{S_0}\,
  \frac{\displaystyle\sum_{i=1}^n \bar w_i\,D_q(x_i,\bar x)
        -\frac12\sum_{i=1}^n\sum_{j=1}^n w_{ij}\,D_q(x_i,x_j)}
       {\displaystyle\min_{M\in\mathbb{R}}\sum_{i=1}^n D_q(x_i,M)}.$$
\end{proposition}

\begin{corollary}\label{cor:geary}
With $q(t)=\frac{1}{2} t^2$,
$$c=\frac{n-1}{2S_0}\,
  \frac{\sum_{i,j}w_{ij}\,D_q(x_i,x_j)}
       {\min_{M\in\mathbb{R}}\sum_i D_q(x_i,M)}.$$
If, in addition, $\bar w_i=S_0/n$ for all $i$, then
$I=1-\frac{n}{n-1}\,c$.
\end{corollary}

The condition $\bar w_i=S_0/n$ holds, for instance, when $\boldsymbol{W}$ is
symmetric with constant row sums, as for binary rook or queen weights on a
regular lattice with toroidal boundary. Row standardization alone does not
suffice, because the column sums of a row-standardized matrix are in general
not constant. Proposition~\ref{prop:moran-decomp} and
Corollary~\ref{cor:geary} show that the Moran and Geary coefficients are two
functionals of the same divergences $\{\BD_q(x_i,x_j)\}$ and
$\{\BD_q(x_i,\bar x)\}$, normalized by the minimal total divergence of the
sample to a single location.

\begin{remark}\label{rem:laplacian}
Let $\bar{\boldsymbol{W}}=(\boldsymbol{W}+\boldsymbol{W}^\top)/2$,
$\boldsymbol{D}_{\bar w}=\mathrm{diag}(\bar w_1,\dots,\bar w_n)$ and
$\boldsymbol{L}=\boldsymbol{D}_{\bar w}-\bar{\boldsymbol{W}}$, the Laplacian
of the weighted graph defined by $\boldsymbol{W}$ \citep{Chung1997}. Since
$\boldsymbol{z}^\top\boldsymbol{W}\boldsymbol{z}
=\boldsymbol{z}^\top\bar{\boldsymbol{W}}\boldsymbol{z}$ and
$\BD_{\Psi_{\boldsymbol{A}}}(\boldsymbol{x},\bar x\boldsymbol{1}_n)
=\frac{1}{2}\boldsymbol{z}^\top\boldsymbol{A}\boldsymbol{z}$,
Proposition~\ref{prop:moran-decomp} reads
\[
  I=\frac{n}{S_0}\,
  \frac{\BD_{\Psi_{\boldsymbol{D}_{\bar w}}}(\boldsymbol{x},\bar x\boldsymbol{1}_n)
        -\BD_{\Psi_{\boldsymbol{L}}}(\boldsymbol{x},\bar x\boldsymbol{1}_n)}
       {\BD_{\Psi_{\boldsymbol{I}_n}}(\boldsymbol{x},\bar x\boldsymbol{1}_n)} .
\]
Three features deserve attention. First, $I$ is not itself a single Bregman
divergence: $\bar{\boldsymbol{W}}$ is nonzero with zero trace, hence
indefinite, so
$\boldsymbol{u}\mapsto\frac{1}{2}\boldsymbol{u}^\top\bar{\boldsymbol{W}}
\boldsymbol{u}$ is not convex; this indefiniteness is also what allows $I$ to
take negative values. The Moran coefficient is, instead, a difference of two
divergences with convex generators. Second, $\boldsymbol{L}$ is positive
semidefinite with $\boldsymbol{L}\boldsymbol{1}_n=\boldsymbol{0}$, so
$\Psi_{\boldsymbol{L}}$ is convex but not strictly convex; consequently
$\BD_{\Psi_{\boldsymbol{L}}}(\boldsymbol{x},M\boldsymbol{1}_n)
=\frac{1}{2}\sum_{i,j}w_{ij} D_q(x_i,x_j)$ does not depend on $M$. This falls
outside the strictly convex setting of Definition~\ref{BD} and is consistent with
the invariance of Geary's numerator to the location of the data. Third,
$\Psi_{\boldsymbol{D}_{\bar w}}$ is strictly convex if and only if
$\bar w_i>0$ for all $i$, that is, if no unit is isolated.
\end{remark}

Corollary~\ref{cor:geary} suggests replacing the quadratic generator in
Geary's coefficient by a general one. Since
$\sum_{i\neq j} D_q(x_i,x_j)=n\sum_i(x_i-\bar x)^2
=2n\min_M\sum_i D_q(x_i,M)$, the coefficient can be written as the ratio of
the $\boldsymbol{W}$-weighted average of the pairwise divergences to their
unweighted average,
\[
  c=\frac{S_0^{-1}\sum_{i,j}w_{ij}\, D_q(x_i,x_j)}
         {\{n(n-1)\}^{-1}\sum_{i\neq j} D_q(x_i,x_j)} .
\]

\begin{definition}\label{def:bgeary}
Let $x_1,\dots,x_n$ take values in an interval $\mathcal{M}$, not all equal,
and let $\psi:\mathcal{M}\to\mathbb{R}$ be strictly convex and
differentiable. For a spatial weights matrix $\boldsymbol{W}=(w_{ij})$ with $w_{ij}\ge 0$, $w_{ii}=0$ and $S_0>0$, as defined at the beginning of Section~\ref{sec:areal}, the Bregman
Geary coefficient is
\[
  c_\psi(\boldsymbol{W})=
  \frac{S_0^{-1}\sum_{i,j}w_{ij}\,\sBD_\psi(x_i,x_j)}
       {\{n(n-1)\}^{-1}\sum_{i\neq j}\sBD_\psi(x_i,x_j)} .
\]
\end{definition}

The coefficient $c_\psi(\boldsymbol W)$ is a normalized $\Gamma$ statistic
\citep{HubertEtAl1981} with $Y_{ij}=\sBD_\psi(x_i,x_j)$; the Bregman framework
supplies a family of scores $Y_{ij}$ with known properties.

\begin{definition}\label{def:geary2}
For the weights, let
\[
  S_1=\frac12\sum_{i\neq j}(w_{ij}+w_{ji})^2,\qquad
  S_2=\sum_{i=1}^n\Bigl(\sum_{j=1}^n w_{ij}+\sum_{j=1}^n w_{ji}\Bigr)^2 ,
\]
and for the data write $b_{ij}=\sBD_\psi(x_i,x_j)$, $i\neq j$, and
\[
  B_0=\sum_{i\neq j}b_{ij},\qquad
  B_1=\sum_{i\neq j}b_{ij}^2,\qquad
  B_2=\sum_{i=1}^n\Bigl(\sum_{j\neq i}b_{ij}\Bigr)^2 .
\]
Let $n_{(k)}=n(n-1)\cdots(n-k+1)$.
\end{definition}

\begin{proposition}\label{prop:bgeary}
Under the conditions of Definitions~\ref{def:bgeary} and \ref{def:geary2}:
\begin{enumerate}
\item[(a)] $c_q(\boldsymbol{W})=c$.
\item[(b)] $c_\psi(\boldsymbol{W})\ge 0$, with equality if and only if
  $x_i=x_j$ for every pair with $w_{ij}>0$.
\item[(c)] If the values are randomly permuted over the units, then
  $\mathbb{E}\{c_\psi(\boldsymbol{W})\}=1$ and, for $n\ge4$,
  \[
    \operatorname{var}\{c_\psi(\boldsymbol{W})\}
    =\frac{n_{(2)}^2\,V}{S_0^2B_0^2}-1,
  \]
  where
  \[
    V=\frac{S_1B_1}{n_{(2)}}
      +\frac{(S_2-2S_1)(B_2-B_1)}{n_{(3)}}
      +\frac{(S_0^2+S_1-S_2)(B_0^2+2B_1-4B_2)}{n_{(4)}} .
  \]

\item[(d)] Let $\mathcal{M}=(0,\infty)$. If
  $\sBD_\psi(\lambda a,\lambda b)=\lambda^k\,\sBD_\psi(a,b)$ for all
  $a,b,\lambda>0$ and some $k\in\mathbb{R}$, then $c_\psi(\boldsymbol{W})$ is
  invariant under rescaling $x_i\mapsto\lambda x_i$, $\lambda>0$. This holds
  with $k=2$, $1$ and $0$ for $\psi(t)=t^2$, $t\log t$ and $-\log t$,
  respectively.
\end{enumerate}
\end{proposition}

Part~(c) gives a normal approximation,
$z=\{c_\psi(\boldsymbol W)-1\}/[\operatorname{var}\{c_\psi(\boldsymbol W)\}]^{1/2}$,
without simulation. For small $n$, or for generators such as $-\log t$ that
produce very skewed $b_{ij}$, the permutation distribution may be far from
normal, and Monte Carlo envelopes remain preferable.  Part~(d) shows that
$c_\psi(\boldsymbol W)$ does not depend on the measurement unit for any of the
usual generators, including the quadratic one. What $\psi(t)=-\log t$ adds is
that observations are compared through their ratio, and that the divergences
$\sBD_\psi(x_i,x_j)$ are themselves unit-free, so that their averages can be
interpreted without normalization.

\begin{remark}\label{rem:bmoran}
Proposition~\ref{prop:moran-decomp} and Corollary~\ref{cor:geary} also extend to
a general generator. Let $z_i=x_i-\bar x$, as before, and
$\tilde z_i=\psi'(x_i)-n^{-1}\sum_{j}\psi'(x_j)$, and define the Bregman Moran
coefficient
\[
  I_\psi(\boldsymbol{W})=\frac{n}{S_0}\,
  \frac{\frac12\sum_{i,j}w_{ij}(z_i\tilde z_j+z_j\tilde z_i)}{\sum_i z_i\tilde z_i}
  =\frac{n}{S_0}\,
  \frac{\sum_i\bar w_i\,z_i\tilde z_i-\sum_{i,j}w_{ij}\,\sBD_\psi(x_i,x_j)}
       {\sum_i z_i\tilde z_i}.
\]
The second equality follows from
$2\,\sBD_\psi(x_i,x_j)=(z_i-z_j)(\tilde z_i-\tilde z_j)$, which also gives
$\sum_iz_i\tilde z_i=n^{-1}\sum_{i\neq j}\sBD_\psi(x_i,x_j)>0$. For $\psi=q$,
$\tilde z_i=z_i$ and $I_q(\boldsymbol{W})=I$. Since
$\sum_iz_i=\sum_i\tilde z_i=0$, random permutation of the values gives
$\mathbb{E}\{I_\psi(\boldsymbol{W})\}=-1/(n-1)$ for every $\psi$, and if
$\bar w_i=S_0/n$ for all $i$, then
$I_\psi(\boldsymbol{W})=1-\frac{n}{n-1}\,c_\psi(\boldsymbol{W})$. For a
nonquadratic $\psi$, however, $I_\psi(\boldsymbol{W})$ is not the coefficient of
the projection in Proposition~\ref{prop:moran}.
\end{remark}

\subsection{Geostatistical Data}\label{sec:geostat}

For geostatistical data, the fixed matrix $\boldsymbol{W}$ is replaced by the
indicator of the lag class $N(h)$, and the first result shows that the
empirical variogram is the Bregman centroid of the pairwise divergences
within each lag class.

\begin{proposition}\label{prop:variogram}
With $q(t)=\frac{1}{2}t^2$,
\[
  \widehat\gamma(h)=\frac{1}{|N(h)|}\sum_{(i,j)\in N(h)}D_q(x_i,x_j)
  =\mathop{\mathrm{argmin}}\limits_{g\in\mathbb{R}}\sum_{(i,j)\in N(h)}
   D_q\bigl(D_q(x_i,x_j),\,g\bigr).
\]
\end{proposition}

Replacing $D_q$ by $\sBD_\psi$ in Proposition~\ref{prop:variogram} gives a
Bregman variogram
$$\widehat\gamma_\psi(h)=|N(h)|^{-1}\sum_{N(h)}\sBD_\psi(x_i,x_j),$$
whose counterpart for marked point patterns is studied in
Section~\ref{sec:marked}.

The link between the empirical  variogram and Geary's coefficient  is direct: taking
$w_{ij}=\mathbf{1}\{(i,j)\in N(h)\}$ gives $S_0=|N(h)|$, and
Corollary~\ref{cor:geary} yields $c=\widehat\gamma(h)/s^2$, where
$s^2=\sum_i(x_i-\bar x)^2/(n-1)$. The variogram is therefore, up to the
sample variance, Geary's coefficient computed with distance-band weights, and
it is again an average of pairwise divergences.

\begin{remark}\label{rem:cressie-hawkins}
The robust variogram estimator of \citet{CressieHawkins1980},
\[
  \bar\gamma(h)=\frac{1}{2}\,
  \frac{\Bigl\{|N(h)|^{-1}\sum_{N(h)}|x_i-x_j|^{1/2}\Bigr\}^4}
       {0.457+0.494/|N(h)|},
\]
fits the pattern of Proposition~\ref{prop:transformation}. Write $d_{ij}=(x_i-x_j)^2$ and $f(t)=t^{1/4}$, $t\ge0$. The numerator of $\bar\gamma(h)$ is
$\frac{1}{2} f^{-1}\bigl(|N(h)|^{-1}\sum_{N(h)}f(d_{ij})\bigr)$, a
quasi-arithmetic (Kolmogorov) mean of the squared increments, just as the
geometric and harmonic means are quasi-arithmetic means with $f=\log$ and
$f(t)=1/t$. Since $f$ is strictly increasing, this mean is
$\mathop{\mathrm{argmin}}\limits_{g\ge0}\sum_{N(h)}D_q\bigl(f(d_{ij}),f(g)\bigr)$,
the Bregman minimizer computed on the transformed data. Hence $\bar\gamma(h)$
is a monotone back-transformation of a Bregman minimizer followed by a bias
correction; its robustness comes from the concavity of $f$, which reduces the
influence of large squared increments. The trimmed Bregman estimator of
Section~\ref{sec:summaries}, applied to $\{D_q(x_i,x_j)\}_{N(h)}$, offers an alternative
route to robustness within the same framework.
\end{remark}

The estimator of \citet{CressieHawkins1980} changes how the classical variogram
is estimated, not the quantity being estimated; the same is true of the
proposal of \citet{Genton1998}, based on a highly robust estimator of scale.
Other proposals change the target. The variograms of order $\nu$, which
average $\frac12|x_i-x_j|^{\nu}$ over $N(h)$ for $0<\nu\le2$, include the
madogram ($\nu=1$) and the rodogram ($\nu=1/2$) \citep{Emery2005}. All of these
depend on the data only through the increments $x_i-x_j$. The Bregman variogram
$\widehat\gamma_\psi(h)$ instead replaces the squared difference by a divergence
that may also depend on the level of the observations; for $\psi(t)=-\log t$ it
compares values only through their ratio. For a nonquadratic $\psi$ it is
therefore not a robust estimator of the classical variogram, but a summary of a
different feature of spatial dependence.

For $\psi(t)=-\log t$, the closest existing summary is the pairwise relative
variogram \citep{IsaaksSrivastava1989}, which averages
$\frac12(x_i-x_j)^2/\{(x_i+x_j)/2\}^2$ over $N(h)$. Both are scale invariant: the
squared difference is divided by the squared arithmetic mean of the pair in the
relative variogram, and by its squared geometric mean, $x_ix_j$, in
$\widehat\gamma_\psi(h)$. With $\ell=\log(x_i/x_j)$, the contributions of a pair are
$2\tanh^2(\ell/2)$ and $2\sinh^2(\ell/2)$, respectively. They agree to second
order for ratios close to one, but the first is bounded by 2, whereas the second
is unbounded and gives more weight to large ratios. The relative variogram is
thus less sensitive to extreme ratios, but it is not generated by a convex
function: by Proposition~S3, $-\log t$ is essentially the only generator whose
symmetrized divergence is scale invariant.

For a random field $Z(\boldsymbol{s})$, $\widehat\gamma_\psi(h)$ estimates
$\gamma_\psi(h)=\mathbb{E}\,\sBD_\psi\{Z(\boldsymbol{s}),Z(\boldsymbol{s}')\}$,
$\|\boldsymbol{s}-\boldsymbol{s}'\|=h$, provided that the bivariate distributions
of $Z$ depend only on $h$, a stronger condition than intrinsic stationarity. For
example, if $\log Z$ is a stationary and isotropic Gaussian field with variance
$\sigma^2$ and variogram $\gamma_L(h)$, and $m=\mathbb{E}\{Z(\boldsymbol{s})\}$,
then (see Web Appendix~A)
\[
  \gamma_q(h)=m^2e^{\sigma^2}\bigl\{1-e^{-\gamma_L(h)}\bigr\},\quad
  \gamma_{t\log t}(h)=m\,\gamma_L(h),\quad
  \gamma_{-\log t}(h)=e^{\gamma_L(h)}-1 .
\]
The three carry the same information, but the first approaches its sill at
shorter distances and the last at longer ones. Since $\gamma_\psi$ need not be
conditionally negative definite, it is an exploratory summary and should not be
used directly for kriging.

\begin{proposition}\label{prop:crossvar}
With $q(t)=\frac{1}{2}t^2$:
\begin{enumerate}
\item[(a)] The cross-variogram is a difference of averages of divergences,
  \begin{align*}
    \widehat\gamma_{xy}(h)
    &=\frac{1}{4|N(h)|}\sum_{(i,j)\in N(h)}
     \bigl\{D_q(x_i+y_i,x_j+y_j)-D_q(x_i-y_i,x_j-y_j)\bigr\}\\
    &=\frac{1}{4}\bigl\{\widehat\gamma_{x+y}(h)-\widehat\gamma_{x-y}(h)\bigr\},
  \end{align*}
  where $\widehat\gamma_{x\pm y}(h)$ is the empirical variogram of the values
  $x_i\pm y_i$.
\item[(b)] For every symmetric $2\times2$ matrix $\boldsymbol{A}$,
  \[
    \frac{1}{|N(h)|}\sum_{(i,j)\in N(h)}
    \BD_{\Psi_{\boldsymbol{A}}}(\boldsymbol{u}_i,\boldsymbol{u}_j)
    =\operatorname{tr}\bigl\{\boldsymbol{A}\,\widehat{\boldsymbol{\Gamma}}(h)\bigr\}.
  \]
  If $\boldsymbol{A}$ is indefinite, $\Psi_{\boldsymbol{A}}$ is not convex, and the
  identity holds for the quadratic form
  $\frac{1}{2}(\boldsymbol{u}_i-\boldsymbol{u}_j)^\top\boldsymbol{A}(\boldsymbol{u}_i-\boldsymbol{u}_j)$,
  which is then not a Bregman divergence.
  Moreover, $\widehat{\boldsymbol{\Gamma}}(h)$ is positive semidefinite, so that
  $|\widehat\gamma_{xy}(h)|\le\{\widehat\gamma_x(h)\,\widehat\gamma_y(h)\}^{1/2}$.
\item[(c)] For every strictly convex and differentiable
  $\Phi:\mathbb{S}^2\to\mathbb{R}$,
  \[
    \widehat{\boldsymbol{\Gamma}}(h)
    =\mathop{\mathrm{argmin}}\limits_{\boldsymbol{G}\in\mathbb{S}^2}
    \sum_{(i,j)\in N(h)}
    \BD_{\Phi}\Bigl\{\tfrac{1}{2}(\boldsymbol{u}_i-\boldsymbol{u}_j)
    (\boldsymbol{u}_i-\boldsymbol{u}_j)^\top,\,\boldsymbol{G}\Bigr\}.
  \]
\end{enumerate}
\end{proposition}

Part~(c) is the matrix counterpart of Proposition~\ref{prop:variogram}: the
variograms and the cross-variogram are jointly the Bregman centroid of the
matrix increments, for every generating function on $\mathbb{S}^2$. Part~(b)
gives the analogue of Remark~\ref{rem:laplacian}. With
$\boldsymbol{C}_{\pm}=\frac{1}{4}(1,\pm1)^\top(1,\pm1)$,
\[
  \widehat\gamma_{xy}(h)=\frac{1}{|N(h)|}\sum_{(i,j)\in N(h)}
  \bigl\{\BD_{\Psi_{\boldsymbol{C}_+}}(\boldsymbol{u}_i,\boldsymbol{u}_j)
  -\BD_{\Psi_{\boldsymbol{C}_-}}(\boldsymbol{u}_i,\boldsymbol{u}_j)\bigr\},
\]
where $\boldsymbol{C}_+-\boldsymbol{C}_-$ has zero diagonal and is therefore
indefinite. As with the Moran coefficient, the cross-variogram is not a single
Bregman divergence but a difference of two divergences whose generators are
convex but not strictly convex, which is why it can take negative values.

The codispersion coefficient admits a representation analogous to
Proposition~\ref{prop:moran}. Write
$\boldsymbol{\Delta}_x(h)=(x_i-x_j)_{(i,j)\in N(h)}$ and
$\boldsymbol{\Delta}_y(h)=(y_i-y_j)_{(i,j)\in N(h)}$ for the vectors of
increments in $\mathbb{R}^{|N(h)|}$, with the pairs listed in a fixed order,
and let $\operatorname{sign}(t)$ be $1$, $0$ or $-1$ according as $t>0$,
$t=0$ or $t<0$.

\begin{proposition}\label{prop:codisp}
Let $\boldsymbol{A}$ be a symmetric positive definite matrix of order
$|N(h)|$, and let $\Psi_{\boldsymbol{A}}$ be defined on $\mathbb{R}^{|N(h)|}$.
Then the problems
$\min_{\beta\in\mathbb{R}}\BD_{\Psi_{\boldsymbol{A}}}\{\boldsymbol{\Delta}_y(h),\beta\boldsymbol{\Delta}_x(h)\}$
and
$\min_{\beta\in\mathbb{R}}\BD_{\Psi_{\boldsymbol{A}}}\{\boldsymbol{\Delta}_x(h),\beta\boldsymbol{\Delta}_y(h)\}$
have the unique solutions
\begin{align*}
  \beta_{\boldsymbol{A}}(y\mid x)&=
  \frac{\boldsymbol{\Delta}_x(h)^\top\boldsymbol{A}\boldsymbol{\Delta}_y(h)}
       {\boldsymbol{\Delta}_x(h)^\top\boldsymbol{A}\boldsymbol{\Delta}_x(h)},
  \\
  \beta_{\boldsymbol{A}}(x\mid y)&=
  \frac{\boldsymbol{\Delta}_x(h)^\top\boldsymbol{A}\boldsymbol{\Delta}_y(h)}
       {\boldsymbol{\Delta}_y(h)^\top\boldsymbol{A}\boldsymbol{\Delta}_y(h)}.
\end{align*}
Let
$\widehat\rho_{\boldsymbol{A}}(h)=\operatorname{sign}\{\beta_{\boldsymbol{A}}(y\mid x)\}
\{\beta_{\boldsymbol{A}}(y\mid x)\,\beta_{\boldsymbol{A}}(x\mid y)\}^{1/2}$. Then
\[
  1-\widehat\rho_{\boldsymbol{A}}(h)^2=
  \frac{\min_{\beta\in\mathbb{R}}\BD_{\Psi_{\boldsymbol{A}}}\{\boldsymbol{\Delta}_y(h),\beta\boldsymbol{\Delta}_x(h)\}}
       {\BD_{\Psi_{\boldsymbol{A}}}\{\boldsymbol{\Delta}_y(h),\boldsymbol{0}\}},
\]
so that $|\widehat\rho_{\boldsymbol{A}}(h)|\le1$, with equality if and only if
$\boldsymbol{\Delta}_y(h)$ is a multiple of $\boldsymbol{\Delta}_x(h)$. For
$\boldsymbol{A}=\boldsymbol{I}_{|N(h)|}$,
$\beta_{\boldsymbol{I}}(y\mid x)=\widehat\gamma_{xy}(h)/\widehat\gamma_x(h)$,
$\beta_{\boldsymbol{I}}(x\mid y)=\widehat\gamma_{xy}(h)/\widehat\gamma_y(h)$ and
$\widehat\rho_{\boldsymbol{I}}(h)=\widehat\rho_{xy}(h)$.
\end{proposition}

Thus the codispersion coefficient is the signed geometric mean of the
coefficients of the two Bregman projections of one vector of increments onto
the other, just as the correlation coefficient is the signed geometric mean of
the two regression slopes, and $1-\widehat\rho_{xy}(h)^2$ is the proportion of
the divergence of $\boldsymbol{\Delta}_y(h)$ from the origin that is not
removed by projecting it onto $\boldsymbol{\Delta}_x(h)$. A diagonal
$\boldsymbol{A}$ weights the pairs of locations; if the lag class is replaced
by all pairs $i\neq j$ and the diagonal entries of $\boldsymbol{A}$ by positive
kernel weights in the distance between $\boldsymbol{s}_i$ and $\boldsymbol{s}_j$,
$\widehat\rho_{\boldsymbol{A}}(h)$ is a codispersion coefficient of the
Nadaraya--Watson type studied by \citet{Cuevas2013}.

As for the variogram, the quadratic generator can be replaced by a general
one. Since the cross-variogram multiplies increments of two variables, we
use the signed square root of the symmetrized divergence,
\[
  d_\psi(a,b)=\operatorname{sign}(a-b)\,\{2\,\sBD_\psi(a,b)\}^{1/2}
  =\operatorname{sign}(a-b)\,\{D_\psi(a,b)+D_\psi(b,a)\}^{1/2},
\]
which satisfies $d_\psi(b,a)=-d_\psi(a,b)$ and $d_\psi(a,b)^2=2\,\sBD_\psi(a,b)$.

\begin{definition}\label{def:bcodisp}
Let $x_1,\dots,x_n$ and $y_1,\dots,y_n$ take values in an interval
$\mathcal{M}$, and let $\psi:\mathcal{M}\to\mathbb{R}$ be strictly convex and
differentiable. The Bregman cross-variogram and the Bregman codispersion
coefficient are
\begin{align*}
  \widehat\gamma_{xy,\psi}(h)&=\frac{1}{2|N(h)|}\sum_{(i,j)\in N(h)}
  d_\psi(x_i,x_j)\,d_\psi(y_i,y_j),
  \\
  \widehat\rho_\psi(h)&=\frac{\widehat\gamma_{xy,\psi}(h)}
  {\{\widehat\gamma_{x,\psi}(h)\,\widehat\gamma_{y,\psi}(h)\}^{1/2}},
\end{align*}
where $\widehat\gamma_{x,\psi}(h)=|N(h)|^{-1}\sum_{N(h)}\sBD_\psi(x_i,x_j)$ is
the Bregman variogram of Section~\ref{sec:geostat}, and
$\widehat\gamma_{y,\psi}(h)$ is defined analogously.
\end{definition}

\begin{proposition}\label{prop:bcodisp}
Under the conditions of Definition~\ref{def:bcodisp}:
\begin{enumerate}
\item[(a)] If $\psi=q$, then $d_q(a,b)=a-b$,
  $\widehat\gamma_{xy,q}(h)=\widehat\gamma_{xy}(h)$ and
  $\widehat\rho_q(h)=\widehat\rho_{xy}(h)$.
\item[(b)] $\widehat\gamma_{xy,\psi}(h)$ with $y_i=x_i$ for all $i$ equals
  $\widehat\gamma_{x,\psi}(h)$, and $|\widehat\rho_\psi(h)|\le1$, with equality
  if and only if the vectors $\bigl(d_\psi(x_i,x_j)\bigr)_{(i,j)\in N(h)}$ and
  $\bigl(d_\psi(y_i,y_j)\bigr)_{(i,j)\in N(h)}$ are proportional. In
  particular, Proposition~\ref{prop:codisp} holds with these vectors in place
  of $\boldsymbol{\Delta}_x(h)$ and $\boldsymbol{\Delta}_y(h)$.
\item[(c)] If $\sBD_\psi(\lambda a,\lambda b)=\lambda^k\,\sBD_\psi(a,b)$ for all
  $a,b\in\mathcal{M}$ and $\lambda>0$ such that $\lambda a,\lambda b\in\mathcal{M}$,
  then $\widehat\rho_\psi(h)$ is invariant under separate rescalings
  $x_i\mapsto\lambda x_i$ and $y_i\mapsto\mu y_i$, $\lambda,\mu>0$. This holds with
  $k=2$, $1$ and $0$ for $\psi(t)=t^2$, $t\log t$ and $-\log t$, respectively.
\item[(d)] If $\mathcal{M}=(0,\infty)$ and $\psi(t)=-\log t$, then
  $d_\psi(a,b)=(a/b)^{1/2}-(b/a)^{1/2}$, and $\widehat\gamma_{xy,\psi}(h)$ itself
  is invariant under separate rescalings of the two variables.
\item[(e)] If the values $y_1,\dots,y_n$ are randomly permuted over the
  locations while $x_1,\dots,x_n$ are kept fixed, then
  $\mathbb{E}\{\widehat\gamma_{xy,\psi}(h)\}=0$.
\end{enumerate}
\end{proposition}

Part~(c) shows that the codispersion coefficient, unlike the cross-variogram,
does not depend on the measurement units for any of the usual generators, and
part~(d) shows that $\psi(t)=-\log t$ also makes the Bregman cross-variogram
unit-free, which is relevant when two positive variables measured in
different units are compared. Part~(e) extends to two variables the
randomization property of Proposition~\ref{prop:bgeary}(c): if the values of one
variable are exchangeable over the locations, the Bregman cross-variogram has
mean zero. Exchangeability, however, excludes spatial autocorrelation. When both
variables are autocorrelated, permuting one of them rejects the hypothesis of no
association too often \citep{CliffordEtAl1989}, and envelopes for
$\widehat\gamma_{xy,\psi}(h)$ and $\widehat\rho_\psi(h)$ should be based on
resampling schemes that preserve the autocorrelation of each variable
\citep{ViladomatEtAl2014}, as in Section~\ref{sec:kola-results}.

\subsection{Marked Point Patterns}\label{sec:marked}

For marked point patterns, the indicator of the lag class is replaced by the
kernel weights $\omega_{ij}(r)$ introduced in Section~\ref{sec:pp}, so the Bregman
variogram of Section~\ref{sec:geostat} becomes a Bregman mark variogram,
which we define directly for a general generator.

\begin{definition}\label{def:markvar}
For a stationary marked point process, the Bregman mark variogram is
\[
  \gamma_\psi(r)=\mathbb{E}\Bigl[\sBD_\psi\bigl(m(\boldsymbol{u}),
  m(\boldsymbol{v})\bigr)\ \Big|\
  \boldsymbol{u},\boldsymbol{v} \mbox{ points of the process with }
  \|\boldsymbol{u}-\boldsymbol{v}\|=r\Bigr],
\]
where $m(\boldsymbol{u})$ denotes the mark of the point $\boldsymbol{u}$ and
the expectation is taken under the second-order Palm distribution, as for
the classical mark variogram \citep{IllianEtAl2008}. Its kernel estimator is
\[
  \widehat\gamma_\psi(r)=
  \frac{\sum_{i\neq j}\omega_{ij}(r)\,\sBD_\psi(m_i,m_j)}
       {\sum_{i\neq j}\omega_{ij}(r)} .
\]
\end{definition}

Since the weights $e_{ij}$ appear in both the numerator and the denominator of
$\widehat\gamma_\psi(r)$, they largely cancel when they vary little among the pairs
at distances close to $r$.

\begin{proposition}\label{prop:markvar}
Under the conditions of Definition~\ref{def:markvar}:
\begin{enumerate}
\item[(a)] $\widehat\gamma_\psi(r)\ge0$, with equality if and only if
  $m_i=m_j$ for every pair with $\omega_{ij}(r)>0$.
\item[(b)] If $\psi=q$, then $\sBD_\psi(a,b)=\frac{1}{2}(a-b)^2$ and
  $\widehat\gamma_\psi(r)$ is the classical kernel estimator of the mark
  variogram \citep{IllianEtAl2008}; it is invariant under translations of the
  marks, $m_i\mapsto m_i+\tau$.
\item[(c)] If $\mathcal M=(0,\infty)$ and $\psi(t)=-\log t$, then
$D_\psi(a,b)=a/b-\log(a/b)-1$ is the Itakura--Saito divergence, and its
symmetrization is
\begin{align*}
\sBD_\psi(a,b)
&=\frac{(a-b)^2}{2ab}
=\frac{T(a,b)^2}{2\{1-T(a,b)\}},
\\
T(a,b)&=1-\frac{\min(a,b)}{\max(a,b)}.
\end{align*}
Hence $\widehat\gamma_\psi(r)$ is invariant under rescaling of the marks,
$m_i\mapsto\lambda m_i$ with $\lambda>0$, and is a weighted average of a strictly
increasing function of the mark differentiation index $T$ of \cite{Pommerening2002}.
\item[(d)] Under random labelling, that is, if conditionally on the locations the
marks $M_1,\dots,M_n$ are exchangeable, then
\[
\mathbb{E}\{\widehat\gamma_\psi(r)\mid \bm s_1,\dots,\bm s_n\}
=\mathbb{E}\{\sBD_\psi(M_1,M_2)\mid \bm s_1,\dots,\bm s_n\}\quad\text{for all } r,
\]
so that $\widehat\gamma_\psi(r)$ is expected to be constant in $r$. If the observed
marks are randomly permuted over the points, the expectation is exactly the
all-pairs average $\{n(n-1)\}^{-1}\sum_{i\neq j}\sBD_\psi(m_i,m_j)$.
\end{enumerate}
\end{proposition}

Part~(d) suggests normalizing by the average divergence over all pairs of
points. The resulting statistic,
\[
  \frac{\widehat\gamma_\psi(r)}
       {\{n(n-1)\}^{-1}\sum_{i\neq j}\sBD_\psi(m_i,m_j)}
  =c_\psi\bigl(\boldsymbol{\Omega}(r)\bigr),
\]
is precisely the Bregman Geary coefficient of Definition~\ref{def:bgeary}
computed with the kernel weights $\boldsymbol{\Omega}(r)$. It fluctuates
around one under random labelling and can be assessed with Monte Carlo
envelopes obtained by permuting the marks \citep{SchlatherEtAl2004}. Thus
Geary's coefficient, the variogram and the mark variogram are the same ratio
of Bregman divergences under three weighting schemes: a fixed matrix
$\boldsymbol{W}$, the indicator of the lag class $N(h)$, and the kernel
weights $\boldsymbol{\Omega}(r)$. Part~(c) is particularly relevant for size
marks, such as tree diameters, for which comparisons should not depend on the
measurement unit.

Other summary statistics for marked point patterns relate to Bregman
divergences as follows.

\emph{(i) Continuous marks.} Stoyan's mark correlation function uses the
test function $f(m_1,m_2)=m_1m_2$, which decomposes as
$m_im_j=\frac{1}{2}(m_i^2+m_j^2)-D_q(m_i,m_j)$, exactly as in the proof of
Proposition~\ref{prop:moran-decomp} (Web Appendix~A); its normalizing constant is
$\widehat\mu^{\,2}$ with
$\widehat\mu=\mathop{\mathrm{argmin}}\limits_M\sum_iD_q(m_i,M)$. Likewise, the
$r$-mark function is the ratio of a weighted Bregman minimizer
(Proposition~\ref{prop:stat_condition}, with weights $\omega_{ij}(r)$) to an
unweighted one (Proposition~\ref{Res:mean}).

\emph{(ii) Categorical marks.} Suppose the marks take $K$ values with overall
type distribution $\widehat{\boldsymbol{p}}=(\widehat p_1,\dots,\widehat p_K)^\top$,
and let
\[
  \widehat p_{kl}(r)=
  \frac{\sum_{i\neq j}\omega_{ij}(r)\,\mathbf{1}\{m_i=k,\,m_j=l\}}
       {\sum_{i\neq j}\omega_{ij}(r)},\qquad k,l=1,\dots,K,
\]
be the normalized estimated mark connection functions; the matrix
$\widehat{\boldsymbol{P}}(r)=(\widehat p_{kl}(r))$ is a distribution on the
$K^2$ ordered pairs of types. Then
\[
  \Delta(r)=\mathrm{KL}\bigl(\widehat{\boldsymbol{P}}(r)\,\big\|\,
  \widehat{\boldsymbol{p}}\,\widehat{\boldsymbol{p}}^\top\bigr)
  =\sum_{k,l}\widehat p_{kl}(r)\log
   \frac{\widehat p_{kl}(r)}{\widehat p_k\,\widehat p_l}
\]
is the Bregman divergence generated by the negative entropy
$\Psi(\boldsymbol{p})=\sum_k p_k\log p_k$ \citep{Banerjee:2005}, applied to
the vectorized $K\times K$ tables. It vanishes if and only if
$\widehat{\boldsymbol{P}}(r)=\widehat{\boldsymbol{p}}\,
\widehat{\boldsymbol{p}}^\top$, the value expected under random labelling,
and when the marginals of $\widehat{\boldsymbol{P}}(r)$ are close to
$\widehat{\boldsymbol{p}}$ it is approximately the mutual information between
the types of two points at distance $r$. It therefore measures segregation
between types as a function of distance. A related decomposition of spatial entropy into distance-specific mutual information terms was given by \citet{Altieri2018}. The joint distribution is needed
here: a divergence based only on the marginal distribution of the type of a
neighbor would vanish even under complete segregation, since that marginal
then equals $\widehat{\boldsymbol{p}}$.

\emph{(iii) Unmarked summaries.} The estimators of the $K$, $F$ and $G$
functions \citep{ripley1976} and of the pair correlation function are
averages over points of (weighted) indicators or kernel values, and by
Proposition~\ref{prop:mult_mean} they are Bregman minimizers for any
generating function, but only in this trivial sense; the $L$ function is a
monotone transformation of $K$. For $F$ and $G$, moreover, the quantity being
averaged is itself a nearest-neighbor or empty-space distance, a minimum
rather than a sum, which is not covered by the framework.

\section{An Application}\label{sec:application}

We illustrate how the generating function changes the description of spatial
dependence, using heavy-metal concentrations in moss from the Kola Peninsula:
positive, strongly right-skewed variables with a few extreme values near known
point sources, for which the squared-difference summaries of
Section~\ref{sec:geostat} are least informative.

\subsection{Kola Moss Data}\label{sec:kola-data}

The Kola Project (1993--1998), carried out by the Geological Surveys of Finland and Norway and the Central Kola Expedition, Russia, sampled about $188\,000$~km$^2$ of northern Finland, northern Norway and the western Kola
Peninsula at a density of roughly one site per $300$~km$^2$
\citep{Reimann1998}. Terrestrial moss takes up its nutrients from the atmosphere, so element concentrations in moss reflect atmospheric deposition. We use the moss layer distributed with the \texttt{R} package
\texttt{StatDA}, which accompanies \citet{Reimann2008}, with $n=594$ sites (282 in Russia, 180 in Finland and 132 in Norway) and Universal Transverse Mercator coordinates, here
in km. We consider nickel (Ni), copper (Cu) and cobalt (Co), emitted by the nickel--copper smelters in the Russian part of the region, and aluminium (Al), a lithogenic element that indicates mineral dust; concentrations are in mg/kg. In the Kola data, values below the detection limit were set to half that limit
\citep{Reimann2008}, so all concentrations are positive. This matters mainly for
$-\log t$, which is sensitive to values close to zero; the smallest values of the
four elements are given in Table~\ref{tab:kola}. Each of these minima occurs only
once, so there is no sign of substituted values among the four elements.

The four elements are strictly positive and strongly right-skewed
(Table~\ref{tab:kola}), and much less skewed on the logarithmic scale.
Mean concentrations of Ni, Cu and Co in Russia are 5.4, 3.8 and 3.3 times
those in Finland and Norway, against 1.6 for Al, and the correlations of the
log-concentrations of Ni with Cu, Co and Al are 0.97, 0.94 and 0.43. The six
highest Ni values, the top 1\% of the sample, are all Russian and form two
clusters in the area of the smelters; these sites take part in only 2\%--3\% of
the pairs in each lag class, but they account for 54\%--72\% of the classical variogram
of Ni at every lag.

\begin{table}[ht]
\centering\footnotesize
\caption{Summaries of the moss data ($n=594$). Concentrations in mg/kg,
elevation in m. Skewness is computed on the original and on the logarithmic
scale.}
\label{tab:kola}
\begin{tabular}{lrrrrrrrrr}
\toprule
 & & & & & & \multicolumn{2}{c}{Skewness} & \multicolumn{2}{c}{Mean} \\
\cmidrule(lr){7-8}\cmidrule(lr){9-10}
 & Mean & Median & SD & Min & Max & Original & Log & Russia & Finland, Norway \\
\midrule
Ni   &  18.75 &   5.36 &  39.44 &  0.96 &  396.0 & 5.37 & 0.68 &  32.76 &   6.08 \\
Cu   &  16.10 &   7.06 &  24.24 &  2.63 &  214.0 & 4.24 & 1.06 &  26.28 &   6.90 \\
Co   &   0.88 &   0.39 &   1.39 &  0.11 &   13.2 & 4.65 & 0.90 &   1.40 &   0.42 \\
Al   & 297.47 & 192.00 & 454.33 & 33.90 & 4850.0 & 6.75 & 1.45 & 372.39 & 229.76 \\
Elevation & 203.09 & 200.00 & 91.00 & 15.00 & 510.0 & 0.32 & $-1.22$ & 185.41 & 219.08 \\
\bottomrule
\end{tabular}
\end{table}

\subsection{Estimation and Results}\label{sec:kola-results}

We use lag classes $N(h)$ of width 25~km ($\delta=12.5$~km) centered at
$h=12.5,37.5,\dots,287.5$ km, and the generators $\psi(t)=t^2$, $t\log t$ and
$-\log t$. The lag classes contain between $1\,604$ and $14\,471$ distinct pairs of
sites, and the largest distance between sites is 630~km. To compare generators on a common scale, the Bregman variogram is
divided by the average of $\sBD_\psi$ over all pairs of sites, which gives the
Bregman Geary coefficient $c_\psi$ of Definition~\ref{def:bgeary} with
lag-class weights; by Proposition~\ref{prop:bgeary}(c) its expectation is one
when the values are permuted over the sites. Pointwise 95\% envelopes are
obtained from 199 random permutations.

\begin{figure}[ht]
\centering
\includegraphics[width=\textwidth]{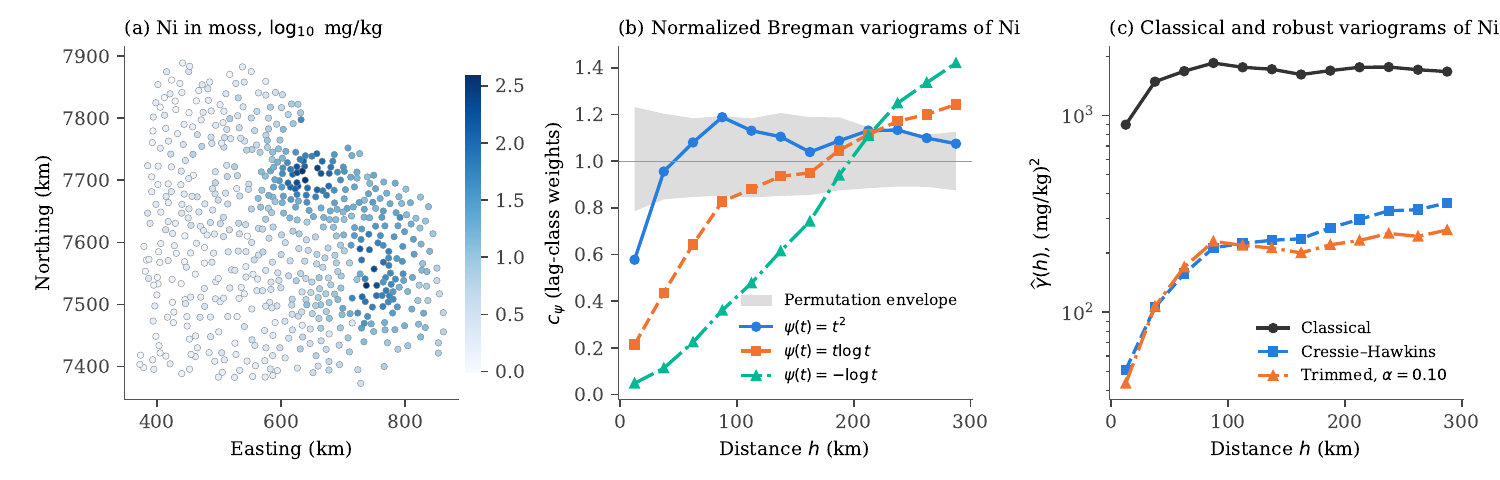}
\caption{Nickel in moss. (a) Concentrations on the $\log_{10}$ scale.
(b) Normalized Bregman variograms $c_\psi$ for three generators, with the
pointwise 95\% permutation envelope (union over generators). (c) Classical,
\citet{CressieHawkins1980} and trimmed ($\alpha=0.10$) variogram estimators,
on the logarithmic scale.}
\label{fig:kola-vario}
\end{figure}

The generator changes the spatial structure that the variogram shows for Ni
(Figure~\ref{fig:kola-vario}b). With $\psi(t)=t^2$, the normalized variogram
lies below the envelope only in the first lag class and fluctuates inside it
from 37.5~km onwards, except for a marginal excess at 237.5~km, so the classical analysis shows spatial structure over a few
tens of kilometres and none beyond. With $t\log t$ and $-\log t$, the variogram increases steadily over the
whole range, from 0.21 to 1.24 and from 0.05 to 1.42, lies below the envelope
up to 112.5~km and 187.5~km, respectively, and above it from 212.5~km. Since $\sBD_{-\log}$ depends only on
the ratio of the two concentrations (Proposition~\ref{prop:markvar}(c)), this
reflects a regional decrease of Ni deposition, by a similar factor, with
distance from the sources, which the squared differences hide because they
are dominated by pairs involving the most contaminated sites. An increase over
the whole domain is the usual sign of a large-scale trend, so these variograms
describe spatial structure including trend, and the distances above should not be
read as the range of a stationary process. Part of the difference between
generators is also expected without any trend, since for a lognormal field the
classical variogram approaches its sill at shorter distances
(Section~\ref{sec:geostat}). The robust
estimators lead to the same conclusion within the quadratic framework
(Figure~\ref{fig:kola-vario}c). The trimmed Bregman estimator of
Remark~\ref{rem:cressie-hawkins} with $\alpha=0.10$ and the estimator of
\citet{CressieHawkins1980} are 5\%--22\% of the classical variogram. Between the
first lag class and 87.5~km they increase four to fivefold, against a
twofold increase for the classical estimator, and the Cressie--Hawkins
estimator keeps increasing beyond, a shape closer to that obtained with
$t\log t$.

\begin{figure}[ht]
\centering
\includegraphics[width=\textwidth]{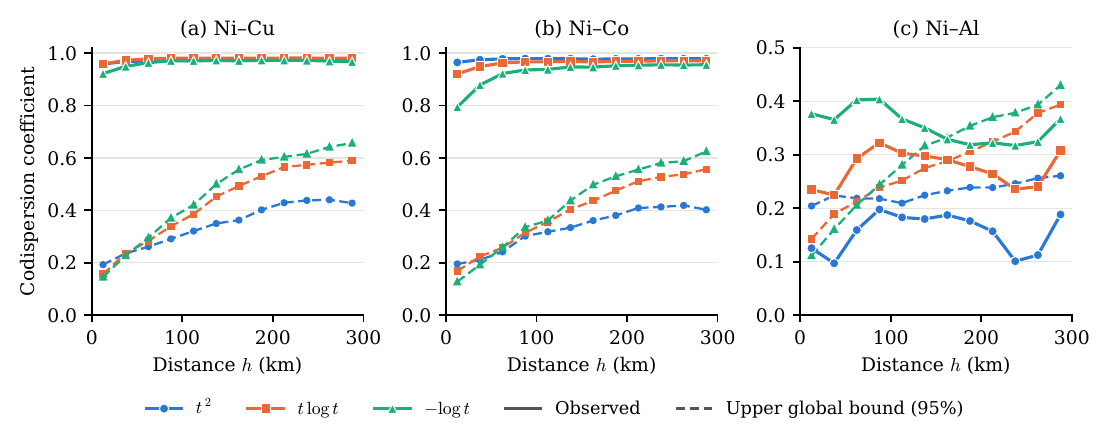}
\caption{Bregman codispersion coefficients $\widehat\rho_\psi(h)$ of Ni with
(a) Cu, (b) Co and (c) Al, for three generators (solid lines). The dashed lines are
the upper bounds of the 95\% global envelopes, one for each generator, obtained
from 999 surrogates that preserve the spatial autocorrelation of the second
variable. The vertical scale of (c) is different.}
\label{fig:kola-codisp}
\end{figure}

The Bregman codispersion coefficients (Definition~\ref{def:bcodisp}) separate
associations that the classical coefficient treats alike
(Figure~\ref{fig:kola-codisp}). For Ni--Cu, $\widehat\rho_\psi(h)\ge0.92$ for
all generators and lags: the two elements are co-emitted, and their association
holds both in absolute and in relative terms. For Ni--Co, the classical
coefficient is at least 0.96 at every lag, whereas with $-\log t$ it is 0.79 in
the first lag class and exceeds 0.94 only beyond 100~km, so that at short
distances the relative variation of Co is only partly explained by that of
Ni. For Ni--Al the ordering is reversed: the classical coefficient is between
0.10 and 0.20, whereas with $-\log t$ it is between 0.32 and 0.40.

To assess these associations, we test the hypothesis that the two elements are
independent while each keeps its own spatial autocorrelation. Following
\citet{ViladomatEtAl2014}, the normal scores of the second element are permuted,
smoothed and rescaled so that their variogram matches the original one, and are
then mapped back to the observed concentrations. From 999 such surrogates we
obtain, for each generator, a 95\% global envelope over the 12 lag classes and a
global $p$-value, based on extreme ranks \citep{MyllymakiEtAl2017}. For Ni--Cu and
Ni--Co, all the coefficients lie above their envelopes at every lag ($p=0.001$).
For Ni--Al, the classical coefficient stays inside its envelope ($p=0.11$),
whereas the coefficients generated by $t\log t$ and $-\log t$ lie above theirs
($p=0.003$ in both cases) at distances up to about 175~km and 150~km,
respectively. These conclusions do not change when the surrogates are generated
for Ni instead of Al, when they are replaced by simulated Gaussian fields with
fitted variograms, or when a quadratic trend in the coordinates is first removed
from the log-concentrations: the $p$-values are then at least 0.14 for $t^2$ and at
most 0.04 for the other two generators. If the trend includes instead the
log-distance to the nearest of the six sites with the highest Ni values, the
classical coefficient also becomes significant ($p=0.015$), which suggests that
the effect of the smelters masks the association. The association between nickel
and mineral dust is thus moderate and is detected up to about 150~km with
$-\log t$, but not with the classical coefficient, which is driven by the few
sites with extreme Ni values.

A natural alternative is to take logarithms and apply the classical
summaries to $\log x_i$. The Bregman framework explains when this is
adequate and what it leaves out. Writing $\ell=\log a-\log b$ for $a,b>0$, the symmetrized divergences
$\sBD_\psi$ of Section~\ref{sec:spatial} for the three generators
$\psi(t)=t^2$, $t\log t$ and $-\log t$ used in Figures~\ref{fig:kola-vario}
and~\ref{fig:kola-codisp} are
\begin{align*}
  \sBD_{t^2}(a,b)&=4ab\,\sinh^2(\ell/2),\\
  \sBD_{t\log t}(a,b)&=(ab)^{1/2}\,\ell\,\sinh(\ell/2),\\
  \sBD_{-\log t}(a,b)&=2\sinh^2(\ell/2)=\cosh\ell-1 ,
\end{align*}
that is, $\sBD_\psi(a,b)=(ab)^{k/2}g_k(\ell)$ with $k=2$, $1$ and $0$, the
degrees of homogeneity of Proposition~\ref{prop:bcodisp}(c). The generators
therefore move from an absolute comparison, weighted by the level of the
concentrations, to a purely relative one. The log-scale variogram uses
$\frac12\ell^2$, the second-order term of $\cosh\ell-1=\frac12\ell^2+\ell^4/24+\cdots$,
and it is not itself a symmetrized Bregman divergence of the original
observations: matching $\sBD_\psi(a,b)$ to $\frac12\ell^2$ as $b\to a$ forces
$\psi''(t)=t^{-2}$, that is, $\psi(t)=-\log t$ up to an affine term, whose
symmetrized divergence is $\cosh\ell-1$. Thus the log transformation
approximates the scale-invariant end of the family, which by
Proposition~S3 is the only exactly scale-invariant generator, and agrees with
it for small ratios, while $\cosh\ell-1$ gives more weight to large ratios.
In the moss data the two analyses lead to the same qualitative conclusions:
the normalized variogram of $\log$ Ni increases from 0.09 to 1.35, against
0.05 to 1.42 with $-\log t$, and the codispersion of $\log$ Ni and $\log$ Al
lies between 0.35 and 0.43, against 0.32 and 0.40. The heavier weight of
large ratios under $-\log t$ sharpens the contrast between short and long
distances. The Bregman summaries, however, remain defined on the original
scale, require no back-transformation, inherit the randomization and
invariance properties of Section~\ref{sec:spatial}, and include the
intermediate geometry $t\log t$, which has no counterpart among transformed
classical summaries and gives an intermediate description of Ni, with the
variogram below the envelope up to about 110~km.

Element concentrations are compositional, and their relative information is
usually studied through log-ratios \citep{FilzmoserEtAl2010}; for spatial data,
the basic tool is the variogram of $\log(x_i/y_i)$
\citep{PawlowskyOlea2004}. The Bregman summaries are closely related to it. By
definition,
\[
  \widehat\gamma_{x,\psi}(h)+\widehat\gamma_{y,\psi}(h)-2\widehat\gamma_{xy,\psi}(h)
  =\frac{1}{2|N(h)|}\sum_{(i,j)\in N(h)}\{d_\psi(x_i,x_j)-d_\psi(y_i,y_j)\}^2 ,
\]
and for $\psi(t)=-\log t$, $d_\psi(a,b)=2\sinh(\ell/2)=\ell+O(\ell^3)$, so the
right-hand side is, to leading order, the empirical variogram of $\log(x_i/y_i)$.
The two approaches are not equivalent, however: log-ratios are unchanged when all
the concentrations at a site are multiplied by a common factor, whereas the
Bregman summaries are invariant only when the factor is the same at all sites.
They describe the joint relative variation of two concentrations over space, and
do not replace a log-ratio analysis.

The codispersion coefficients do not depend on the units for any of the three
generators (Proposition~\ref{prop:bcodisp}(c)), whereas the cross-variograms
do unless $\psi(t)=-\log t$ (Proposition~\ref{prop:bcodisp}(d)). For Ni and
elevation, expressing Ni in percent and elevation in feet multiplies
$\widehat\gamma_{xy,q}(h)$ by $3.3\times10^{-4}$ and
$\widehat\gamma_{xy,\psi}(h)$ for $\psi(t)=t\log t$ by $1.8\times10^{-2}$, and leaves $\widehat\gamma_{xy,\psi}(h)$ for $\psi(t)=-\log t$ unchanged.
For the trimmed estimator, the subset retained in each lag class is, in one
dimension, a block of consecutive order statistics of
$\{D_q(x_i,x_j)\}_{(i,j)\in N(h)}$, so the estimator of Lemma~S2 is computed
exactly by scanning these blocks.

A complementary illustration, applying the location and dispersion summaries of Section~\ref{sec:summaries} to daily air-quality records from Santiago, Chile, is given in Web Appendix~C.

\section{Conclusions}\label{sec:conclusion}

Viewing exploratory summaries as minimizers, or ratios of sums, of Bregman
divergences places measures of location and of spatial association on a
common footing. Once the generating function, the minimized argument and the
minimization set are made explicit, Moran's and Geary's coefficients, the
variogram and cross-variogram, the codispersion coefficient and the mark
variogram appear as instances of a few constructions: Bregman centroids,
Bregman projections, and ratios or differences of weighted sums of
divergences. Several known facts become direct consequences of the
representation, such as the invariance of Geary's numerator to the location
of the data and the bound $|\widehat\rho_{xy}(h)|\le1$ for the codispersion
coefficient, and new statistics follow naturally, including a variogram, a
cross-variogram and a mark variogram that do not depend on the measurement units
of positive variables, and versions of the normalized coefficients that compare
observations in relative terms.

The generating function is a modeling decision rather than a technical
device. The generators $\psi(t)=t^2$, $t\log t$ and $-\log t$ compare
observations in absolute, intermediate and purely relative terms, and the
analysis of log-transformed data approximates the last of these. In the
Kola moss data this choice changed the conclusions: the quadratic summaries,
dominated by a few sites near the smelters, showed little spatial structure in
nickel beyond a few tens of kilometres and no detectable association with mineral dust, whereas the
scale-invariant generator revealed a regional trend, which the quadratic
summaries mask, and a moderate association at distances up to about 150~km. The
illustration in Web Appendix~C shows that the choice also determines which
observations a trimmed estimator regards as extreme. In practice, we
recommend computing the summaries for several generators and treating their
disagreement as information about the role of extreme values and of the
measurement scale.

How should the generator be chosen? Throughout the paper $\psi$ has been fixed
in advance, in the same way as the loss function in statistical decision
theory, and there are good reasons for doing so. Bregman divergences are
exactly the loss functions for which the mean is the optimal point predictor
\citep{Savage1971,BanerjeeGuoWang2005}, and a loss function should be
specified before the data are analysed, as a statement of which discrepancies
matter for the question at hand \citep{Gneiting2011}. For spatial summaries
this statement is made through the invariance required of them: absolute
comparisons call for $\psi(t)=t^2$; comparisons of positive variables that do
not depend on the measurement units call for $\psi(t)=-\log t$, which by
Proposition~S3 is essentially the only generator with this property; and
$t\log t$ lies between them. The three generators belong to the family
$\psi_k(t)=t^k/\{k(k-1)\}$, $k\in\mathbb{R}$, with $\psi_1(t)=t\log t$ and
$\psi_0(t)=-\log t$ obtained as limits up to affine terms, which do not change
the divergence. Since $\psi_k''(t)=t^{k-2}$, the symmetrized divergences are
homogeneous of degree $k$, and the family coincides with the
$\beta$-divergences \citep{CichockiAmari2010} and with the homogeneous losses
of \citet{Patton2011}. Fixing $\psi$ thus amounts to fixing the degree $k$ of
homogeneity, that is, how strongly the comparison of two observations should
depend on their level.

Choosing the generator from the data is a different problem, which we have
not addressed. It cannot be settled by comparing the Bregman criteria
themselves, because divergences with different generators are on different
scales and each generator is optimal under its own loss; an external
criterion is needed. Three routes seem natural. First, regular Bregman
divergences are in one-to-one correspondence with regular exponential
families \citep{Banerjee:2005}, and $\psi_k$ corresponds to the Tweedie model with variance function $V(\mu)=\mu^{p}$, $p=2-k$ \citep{Jorgensen1987}: the
Gaussian, Poisson and gamma models for $k=2$, $1$ and $0$. Selecting $k$ is
therefore equivalent to selecting a mean--variance relationship. The power $p$ can be estimated by profile likelihood \citep{DunnSmyth2005} or, more simply, as the slope of $\log(x_i-x_j)^2$ against $\log(x_ix_j)^{1/2}$ over the pairs in the first lag classes, a spatial version of Taylor's power law \citep{Taylor1961}. Since
$\sBD_{\psi_k}(a,b)\approx\frac12(a-b)^2(ab)^{(k-2)/2}$ when $a/b$ is close to one, the value $\widehat k=2-\widehat p$ makes the pairwise divergences approximately free of the level of the data. This is the Bregman analogue of choosing a variance-stabilizing or Box--Cox transformation
\citep{BoxCox1964}, but it keeps the original scale, and restricting it to
short lags limits the confounding between level and location that a regional trend, as in the Kola data, would otherwise introduce. Second, $k$ can be treated as a tuning parameter that balances efficiency against sensitivity to extreme values, as for the density power divergence
\citep{BasuEtAl1998,WarwickJones2005}, and chosen, for instance, to minimize a
resampling estimate of the variability of $c_{\psi_k}$ or
$\widehat\rho_{\psi_k}(h)$ under a scheme that preserves the spatial
dependence. Third, when the aim is to detect spatial structure or association
rather than to estimate it, the generators can be combined instead of
selected. The maximum over a grid of values of $k$ of the standardized
departures of $c_{\psi_k}$ from one, calibrated with the same permutations or
surrogates, gives a valid global test, whereas reporting the generator with
the smallest $p$-value does not. In every case, the summaries can be displayed as continuous functions of $k$, which turns the recommendation to compute them for several generators into a sensitivity analysis over a one-parameter
family.

The framework has limitations. It does not cover summaries based on minima
or depth, such as the Tukey median or nearest-neighbor distances. The Bregman
variograms of nickel were computed without removing the regional trend, so they do
not separate trend from stationary dependence. The
permutation envelopes used for them assess departures from exchangeability and
do not account for trends or for the sampling variability of the summaries
under spatial dependence.

Several extensions, on the other hand, need no new theory, because they only
change the weights in the constructions of Section~\ref{sec:spatial}. For
spatio-temporal observations $x_i=Z(\mathbf{s}_i,t_i)$,
$i=1,\dots,n$, the weights
$w_{ij}=\mathbf{1}\{\|\mathbf{s}_i-\mathbf{s}_j\|\in H_k,\ |t_i-t_j|\in U_l\}$,
for spatial and temporal lag classes $H_k$ and $U_l$, turn the Bregman
variogram into a spatio-temporal Bregman variogram $\gamma_\psi(H_k,U_l)$.
It reduces to the usual empirical space--time variogram when $\psi(t)=t^2$
and does not depend on the measurement units when $\psi(t)=-\log t$. In the
same way, a space--time weights matrix gives a spatio-temporal Bregman Geary
coefficient, the terms
$\sum_j w_{ij}\,\tfrac12\{D_\psi(x_i,x_j)+D_\psi(x_j,x_i)\}$ of its
numerator give local indicators of spatial association in the sense of
\citet{Anselin1995}, and pairwise Bregman codispersion coefficients can be arranged in a matrix for more than two variables. Permutation envelopes are available for all of them without change. The same applies to data on
networks: with weights given by adjacency, or by indicators of classes of shortest-path or resistance distance \citep{AnderesEtAl2020}, the Bregman Geary coefficient and the Bregman variogram are defined on graphs and linear
networks, and the numerator of the Bregman Geary coefficient becomes a Bregman version of the Laplacian quadratic form that measures the smoothness of a signal on a graph.

Several questions remain open, and they outline a natural continuation of
this work. The first concerns the sampling properties of the new statistics
under spatial dependence, beyond the permutation null hypothesis of
exchangeability. For a process $Z(\boldsymbol s)$ whose bivariate
distributions depend only on the lag, the population Bregman variogram
$\gamma_\psi(\boldsymbol h)=\mathbb{E}\,\sBD_\psi\{Z(\boldsymbol s),
Z(\boldsymbol s+\boldsymbol h)\}$ is estimated by $\widehat\gamma_\psi(h)$, an
average of dependent pairwise divergences. Under increasing-domain asymptotics,
strong mixing and moment conditions on $\sBD_\psi$, which for
$\psi(t)=-\log t$ involve the ratios $Z(\boldsymbol s)/Z(\boldsymbol s')$,
consistency and asymptotic normality should follow from central limit
theorems for mixing random fields \citep{Bolthausen1982}, as for the classical
variogram \citep{LahiriEtAl2002}. The delta method would then give the
asymptotic distributions of the Bregman Geary and codispersion coefficients,
which are smooth functions of such averages. The same questions arise for
spatio-temporal fields. These results would also support model-based
inference on $\gamma_\psi$, including fitting parametric models to it. The
second question is the choice of generator. A convenient choice is the family $\{\psi_\alpha\}_{\alpha\in\mathbb{R}}$ of functions
$\psi_\alpha:(0,\infty)\to[0,\infty)$ defined by
\[
  \psi_\alpha(t)=
  \begin{cases}
    \dfrac{t^\alpha-\alpha t+\alpha-1}{\alpha(\alpha-1)}, & \alpha\neq 0,1,\\[8pt]
    t\log t-t+1, & \alpha=1,\\[4pt]
    t-1-\log t, & \alpha=0.
  \end{cases}
\]
which is continuous in $\alpha$, satisfies $\psi_\alpha(1)=\psi_\alpha'(1)=0$
and $\psi_\alpha''(t)=t^{\alpha-2}$, and contains, up to affine terms and
positive factors, the three generators used in
Section~\ref{sec:application}. Its symmetrized divergences are homogeneous of
degree $\alpha$, so the parameter moves continuously from absolute
($\alpha=2$) to purely relative ($\alpha=0$) comparisons. Within this family,
the selection of $\psi$ reduces to the estimation of a single parameter,
along the lines discussed above, and the asymptotic theory could be developed
jointly in $\alpha$ and in the lag.

The third question concerns robustness. By
Proposition~\ref{prop:variogram}, $\widehat\gamma_\psi(h)$ solves the
estimating equation $\sum_{N(h)}\{\sBD_\psi(x_i,x_j)-g\}=0$, so it is an
$M$-estimator, and its influence function and breakdown point can be studied
with the usual tools \citep{HampelEtAl1986}. For every $\alpha$ the
divergence is unbounded, in the differences when $\alpha=2$ and in the ratios
when $\alpha=0$, so no member of the family is robust in the classical sense.
The generators instead change which observations are regarded as extreme, as
the Kola data show. Replacing the identity in this estimating equation by a
bounded score, or trimming the pairwise divergences as in
Remark~\ref{rem:cressie-hawkins}, would combine the choice of geometry with
bounded influence. A systematic study should assess these estimators under
contamination, in particular under spatially clustered outliers such as
those near the smelters, which affect whole groups of pairs at short lags and
are more damaging than isolated outliers \citep{Genton1998,MarchantLark2007}.
It should also compare them with the classical, log-transformed,
\citet{CressieHawkins1980} and \citet{Genton1998} estimators. Finally, it
remains to establish whether the matrix of Bregman codispersion coefficients
is positive semidefinite, as it is for the quadratic generator.

\section*{Supplementary Material}
Web Appendix~A contains the proofs of the results in the main text, Web Appendix~B further results on location and dispersion summaries, Web Appendix~C an illustration with air-quality data from Santiago, Chile, and Web Appendix~D a result on the invariance of Bregman divergences under changes of scale.

\section*{Disclosure Statement}\label{disclosure-statement}
The authors declare no conflicts of interest.

\section*{Data Availability Statement}\label{data-availability-statement}
The air-quality data used in Web Appendix~C are publicly available at \url{https://sinca.mma.gob.cl}. The Kola moss data analysed in Section~\ref{sec:application} are publicly available as the data set \texttt{moss} in the \texttt{R} package \texttt{StatDA}, available from the Comprehensive R Archive Network at \url{https://CRAN.R-project.org/package=StatDA}. The code that reproduces the analyses and figures of
Section~\ref{sec:application} is available from the corresponding author upon
request.

\section*{Acknowledgements}
This work was partially supported by AC3E, UTFSM, under grant AFB240002. R. Vallejos also acknowledges financial support  from Fondecyt, grant 1230012.
Professor Dipak Dey's research was supported through a sabbatical grant from the University of Connecticut, USA. He also acknowledges Professor Anand N. Vidyashankar from George Mason University for giving many helpful suggestions, which improved the quality of this paper.

\bibliography{bibliography1.bib}

\end{document}